\documentclass[11pt,a4paper]{article}
\usepackage[T1]{fontenc}
\usepackage[utf8]{inputenc}
\usepackage{lmodern}
\usepackage{amsmath,amssymb,amsthm,mathtools}
\usepackage{booktabs,microtype}
\usepackage[left=25mm,right=25mm,top=25mm,bottom=24mm,headheight=14pt,headsep=6mm]{geometry}
\usepackage{fancyhdr}
\usepackage[hidelinks,bookmarksnumbered=true]{hyperref}
\hypersetup{
  pdftitle={Shifted Walk Inequalities for Subdivision Graphs},
  pdfauthor={Sven Kosub and Hanjo T\"aubig},
  pdfsubject={Walk counts in bipartite graphs with one regular part},
  pdfkeywords={subdivision graph, walk inequality, Zagreb indices, signless Laplacian}}
\newtheorem{lemma}{Lemma}
\newtheorem{theorem}[lemma]{Theorem}
\newtheorem{proposition}[lemma]{Proposition}
\newtheorem{corollary}[lemma]{Corollary}
\newcommand{\one}{\mathbf{1}}
\newcommand{\N}{\mathbb{N}_0}
\newcommand{\NN}{\mathbb{N}_0}
\newcommand{\Bclass}{\mathcal B}
\newcommand{\tr}{\mathsf T}
\newcommand{\email}[1]{\href{mailto:#1}{\texttt{#1}}}
\newcommand{\paperlink}[2]{\href{#1}{#2}}
\newcommand{\doi}[2]{\href{https://doi.org/#1}{#2}}
\title{\vspace{-9mm}\LARGE\bfseries Shifted Walk Inequalities for Subdivision Graphs}
\author{Sven Kosub\thanks{Department of Computer and Information Science,
University of Konstanz, Germany.\hfill\break\hspace*{1.8em}\email{Sven.Kosub@uni-konstanz.de}}
\qquad Hanjo T\"aubig\thanks{Xplain Data, M\"unchen, Germany.\hfill\break\hspace*{1.8em}\email{hanjo.taeubig@xplain-data.com}}}
\date{\normalsize December 31, 2026\vspace{-5mm}}
\begin{document}
\maketitle

\begin{abstract}
Let \(w_k(H)\) denote the number of walks of length \(k\) in a graph \(H\). We prove that, for nonnegative integers \(h,a,b\), the inequality
\[
w_{h+a}(H)w_{h+b}(H)\leq w_h(H)w_{h+a+b}(H)
\]
holds for every subdivision graph \(H\) if and only if at least one of \(h,a,b\) is even. In particular, the case \(h=0\) establishes the supermultiplicativity of the normalized walk counts \(w_k(H)/|V(H)|\), answering a question posed by Täubig. We also characterize equality in this case. The same parity criterion holds for the larger class of bipartite graphs in which all vertices of one part have the same degree. Our proof expresses even and odd walk counts in terms of the moments of a single positive semidefinite matrix.\end{abstract}

\section{Introduction}\label{sec:intro}

We consider finite undirected (multi-)graphs without loops. Parallel edges are allowed
and distinguished when counting walks. For $k\in\N=\{0,1,\ldots\}$, let
$w_k(H)$ be the number of walks of length $k$ in $H$. Thus
$w_k(H)=\one^\tr A(H)^k\one$, where the adjacency matrix $A(H)$ counts edge multiplicities and
$\one$ is the all-ones vector. In particular, $w_0(H)=|V(H)|$ and
$w_1(H)=2|E(H)|$.

Consider a (multi-)graph $G$ having $n$ vertices and $m$ edges. Its subdivision graph $S_G$ is
obtained by subdividing each edge once. It is bipartite, with $n+m$ vertices. Its two parts consist
of the original vertices and the $m$ new vertices, one for each edge of $G$.
Every new vertex has degree two, whereas the degrees of the original vertices
are unchanged.

T\"aubig~\cite{T16} asked whether, for every graph $G$ and all $a,b\in\NN$,
\begin{equation}\label{eq:base}
  w_a(S_G)\,w_b(S_G)\le w_0(S_G)\,w_{a+b}(S_G).
\end{equation}
For $n>0$, this asks whether the average number of walks per starting vertex,
$w_k(S_G)/(n+m)$, is supermultiplicative in $k$. For even $a+b$ the inequality
holds for all graphs. For every positive pair $a,b$ of odd sum, there are
counterexamples among general graphs~\cite{LMSM84}. For $(a,b)=(1,2)$
there are counterexamples even among bipartite graphs~\cite{HV,TWKH}.

Theorem~\ref{thm:base} answers T\"aubig's question affirmatively.
We then ask for which triples $h,a,b\in\NN$ the shifted inequality
\begin{equation}\label{eq:shift}
 w_{h+a}(H)\,w_{h+b}(H)\le w_h(H)\,w_{h+a+b}(H)
\end{equation}
holds for every subdivision graph $H$. By Theorem~\ref{thm:shift}, this is
the case exactly when at least one of $h,a,b$ is even. The path $P_3=S_{K_2}$
violates~\eqref{eq:shift} for every triple of odd integers.

Each column of the unsigned incidence matrix of $G$ has sum two.
Allowing an arbitrary common column sum leads to the class $\Bclass$ of bipartite graphs admitting a bipartition $(X,Y)$ in which
all vertices of $Y$ have the same degree. This class includes, for instance,
the incidence graphs of uniform hypergraphs. We show that passing from
subdivision graphs to $\Bclass$ leaves the set of valid triples unchanged.

\section{Related Work}\label{sec:related}

\noindent\textbf{Walk inequalities.}
%A general overview of results regarding the number of walks in graphs and related inequalities
%can be found in the book \cite{T17} that is based on the habilitation thesis of T\"aubig \cite{T15}.
Täubig’s monograph \cite{T17}, based on his habilitation thesis \cite{T15}, surveys inequalities for the number of walks in graphs.
For arbitrary undirected graphs, the even-sum inequality of
Lagarias, Mazo, Shepp, and McKay~\cite{LMSM83,LMSM84} is a special case
of the sandwich theorem of T\"aubig et al.~\cite[Theorem~4]{TWKH},
\begin{equation}\label{eq:old}
 w_{2r+t}\,w_{2r+2s+t}\le w_{2r}\,w_{2(r+s+t)}
 \qquad (r,s,t\in\NN).
\end{equation}
This covers precisely the triples in~\eqref{eq:shift} for which $h$ and
$h+a+b$ are both even. For even $h$ and positive $a,b$ of opposite parity, T\"aubig~\cite[Section 2.3]{T14} constructed counterexamples to~\eqref{eq:shift}.
The matrix version of~\eqref{eq:old} goes back to Marcus and Newman~\cite{MN}.
T\"aubig and Weihmann~\cite{TW} proved weighted versions, including a
stronger inequality for positive semidefinite matrices.

\medskip\noindent\textbf{Zagreb indices.}
For a graph $H$ with vertex degrees $d_v$, the Zagreb indices are
\[
 M_1(H)=\sum_{v\in V(H)}d_v^2=w_2(H),\qquad
 M_2(H)=\sum_{\{u,v\}\in E(H)}d_ud_v=\tfrac12w_3(H).
\]
The inequality $M_1(H)/|V(H)|\le M_2(H)/|E(H)|$ for graphs with at least one edge is equivalent to $w_1w_2\le w_0w_3$.
Hansen and Vuki\v{c}evi\'c~\cite{HV} proved it for simple graphs of maximum degree at most four, and Vuki\v{c}evi\'c and Graovac~\cite{VG}
proved it for trees. For trees, Cai, Chen, Zeng, and Zhang~\cite{CCZZ}
recently proved $w_1w_k\le w_0w_{k+1}$ for every $k\ge1$.

\medskip\noindent\textbf{Subdivision graphs.}
Ili\'c and Stevanovi\'c~\cite[Theorem~4.1]{IS} established the Zagreb
indices inequality for subdivision graphs of simple graphs. They also
showed that equality holds precisely when the original graph is regular.
T\"aubig~\cite[Theorems~11 and~12]{T16} proved~\eqref{eq:base} for $(a,b)=(1,4)$ and $(2,3)$, the first case already appearing in~\cite{T15}.
These results cover all positive pairs of odd sum below seven.

\section{Main Results}\label{sec:main}
\subsection{Walk Counts in Bipartite Graphs}\label{sec:blocks}

Let \(H\) be a bipartite graph with bipartition \((X,Y)\) and biadjacency matrix \(B\) with rows indexed by $X$ and columns by $Y$. Since
\[
A(H)=\begin{pmatrix}0&B\\B^\tr &0\end{pmatrix},
\]
we have, for every \(k\in\mathbb N_0\),
\[
% A(H)=\begin{pmatrix}0&B\\B^\tr&0\end{pmatrix},
% \qquad A(H)^2=\begin{pmatrix}B B^\tr &0\\0&B^\tr B\end{pmatrix}
 \quad A(H)^{2k}=\begin{pmatrix}(B B^\tr)^k&0\\0&(B^\tr B)^k\end{pmatrix},
 \quad A(H)^{2k+1}=\begin{pmatrix}0&(B B^\tr)^k B\\(B^\tr B)^kB^\tr&0\end{pmatrix}.
\]
Put $Q=BB^\tr$ and write $w_j=w_j(H)$.
With $\one_X$ and $\one_Y$ denoting the all-ones vectors on the two parts, this results in
\begin{equation*}%\label{eq:blocks}
 w_{2k}=\one_X^\tr Q^k\one_X+\one_Y^\tr(B^\tr B)^k\one_Y,
 \qquad
 w_{2k+1}=2\one_X^\tr Q^k B\one_Y.
\end{equation*}

\begin{lemma}\label{lem:moments}
Suppose that every vertex of $Y$ has degree $d>0$. Put
$s_k=\one_X^\tr Q^k\one_X$. Then, for all $k\ge0$,
\begin{equation}\label{eq:moments}
  w_{2k}=s_k+\frac{1}{d^2}s_{k+1},
  \qquad
  w_{2k+1}=\frac{2}{d}s_{k+1}.
\end{equation}
\end{lemma}

\begin{proof}
The degree assumption gives $B^\tr\one_X=d\one_Y$. Hence
\[
 \one_Y^\tr(B^\tr B)^k\one_Y
 =d^{-2}\one_X^\tr B(B^\tr B)^k B^\tr\one_X
 =d^{-2}s_{k+1}.
\]
Substitute this identity and $B\one_Y=d^{-1}Q\one_X$ into the two walk-count formulas above.
%into~\eqref{eq:blocks}.
\end{proof}

\subsection{Subdivision Graphs}\label{sec:subdivision}

Take $X=V(G)$ and index the inserted vertices of $S_G$ by $Y=E(G)$.
Then, $B$ is the unsigned incidence matrix of $G$ and $Q=BB^\tr=D(G)+A(G)$ is its signless Laplacian, where $D(G)$ is the diagonal degree matrix.
Each column of $B$ has sum two. Thus, Lemma~\ref{lem:moments} gives
\begin{equation}\label{eq:sub}
 w_{2k}=s_k+\tfrac14s_{k+1},\qquad w_{2k+1}=s_{k+1},
 \qquad s_0=n,\quad s_1=4m.
\end{equation}
Throughout this subsection, we write $w_k=w_k(S_G)$.

\begin{theorem}\label{thm:base}
For every graph $G$ and all $a,b\in\NN$,
\[
 w_a w_b \le w_0 w_{a+b}.
\]
More precisely, for $i\ge1$ and $j\ge0$ we have
\begin{equation}\label{eq:chain}
 w_{2i}w_{2j+1}\le w_1w_{2(i+j)}\le w_0w_{2(i+j)+1}.
\end{equation}
\end{theorem}

\begin{proof}
If $G$ has no edges, all the assertions hold with equality. Otherwise, $s_k>0$
for all $k$, since $Q$ is positive semidefinite and $s_1>0$. The sequence
$(s_k)_{k\ge0}$ is log-convex. Indeed, Cauchy--Schwarz gives
\[
 s_{k+1}^2
 =\bigl\langle Q^{k/2}\one_X,Q^{(k+2)/2}\one_X\bigr\rangle^2
 \le s_k s_{k+2}.
\]
Thus, $s_{k+1}/s_k$ is nondecreasing. In particular
$s_1s_k\le s_0s_{k+1}$. By~\eqref{eq:sub} this yields
\begin{equation*}%\label{eq:first}
 w_1w_{2k}=s_1s_k+\tfrac14s_1s_{k+1}
 \le (s_0+\tfrac14s_1)s_{k+1}=w_0w_{2k+1}.
\end{equation*}
More generally, for $r\ge1$ and $j\ge0$,
\[
 \frac{s_{r+j}}{s_r}
 =\prod_{\ell=0}^{j-1}\frac{s_{r+\ell+1}}{s_{r+\ell}}
 \ge\prod_{\ell=0}^{j-1}\frac{s_{\ell+2}}{s_{\ell+1}}
 =\frac{s_{j+1}}{s_1}.
\]
Using this bound for $r=i$ and $r=i+1$, we obtain
\[
 w_{2i}w_{2j+1}
 =(s_i+\tfrac14s_{i+1})s_{j+1}
 \le s_1(s_{i+j}+\tfrac14s_{i+j+1})
 =w_1w_{2(i+j)}.
\]
Together with the preceding estimate for $k=i+j$, this proves~\eqref{eq:chain} and settles the case of odd $a+b$ with $a,b>0$. For even $a+b$ use~\eqref{eq:old}
with $r=0$. If either index is zero, equality is immediate.
\end{proof}

We next shift all four indices in the mixed-parity case by an even number. The matrix inequality behind this step states that for a real symmetric positive semidefinite matrix $P$, a real vector $z$, and $u,v\in\NN$,
\begin{equation}\label{eq:psd}
 (z^\tr P^u z)(z^\tr P^v z)
 \le (z^\tr z)(z^\tr P^{u+v}z).
\end{equation}
It follows from the argument of Lagarias et al.~\cite[Theorem~2]{LMSM84} and is a special case of~\cite[Theorem~3]{TW}.

\begin{proposition}\label{prop:even}
For all $r,i,j\in\NN$,
\[
 w_{2(r+i)}\,w_{2(r+j)+1}
 \le w_{2r}\,w_{2(r+i+j)+1}.
\]
\end{proposition}

\begin{proof}
Apply~\eqref{eq:psd} with $P=Q$ first to $x=Q^{r/2}\one_X$ and $(u,v)=(i,j+1)$, then to $y=Q^{(r+1)/2}\one_X$ and $(u,v)=(i,j)$.
These powers exist since $Q$ is positive semidefinite. The two bounds are
\begin{align*}
 s_{r+i}s_{r+j+1}   &\le s_r s_{r+i+j+1},\\
 s_{r+i+1}s_{r+j+1} &\le s_{r+1}s_{r+i+j+1}.
\end{align*}
Add one quarter of the second inequality to the first and use~\eqref{eq:sub}.
\end{proof}

\subsection{Shifted Walk Inequalities}\label{sec:shift}

Proposition~\ref{prop:even} establishes \eqref{eq:shift} for subdivision graphs when \(h\) is even and \(a\) and \(b\) have opposite parity.
The first inequality in~\eqref{eq:chain} already gives an odd shift, namely $(h,a,b)=(1,2i-1,2j)$ in~\eqref{eq:shift}.
We now use Lemma~\ref{lem:moments} to treat both parities for the full class $\Bclass$.

\begin{theorem}\label{thm:shift}
Let $h,a,b\in \N$. The following statements are equivalent.
\begin{enumerate}
 \item At least one of $h,a,b$ is even.
 \item $w_{h+a}(H)w_{h+b}(H)\le w_h(H)w_{h+a+b}(H)$ for every $H\in\Bclass$.
 \item $w_{h+a}(H)w_{h+b}(H)\le w_h(H)w_{h+a+b}(H)$
 for every subdivision graph $H=S_G$.
\end{enumerate}
\end{theorem}

\begin{proof}
Assume the first statement and fix $H\in\Bclass$. 
If $H$ has no edges, equality holds. 
Otherwise use the notation of Lemma~\ref{lem:moments} and write $w_j=w_j(H)$. 
Let $Q=\sum_{\nu=1}^r q_\nu P_\nu$ be the spectral decomposition of $Q=BB^\tr$, with distinct eigenvalues
$0\le q_1<\cdots<q_r$ and orthogonal projections $P_\nu$. 
Then
\[
 s_k=\sum_{\nu=1}^r \alpha_\nu q_\nu^k,
 \qquad
 \alpha_\nu=\one_X^\tr P_\nu\one_X=\|P_\nu\one_X\|^2\ge0,
\]
where $x^0=1$ also at $x=0$.
For a fixed shift $h$, substituting the spectral representation of $s_k$ into~\eqref{eq:moments} gives
\begin{equation*}%\label{eq:spectral}
 w_{h+j}=\sum_{\nu=1}^r\beta_\nu f_j(q_\nu),
 \qquad w_h=\sum_{\nu=1}^r\beta_\nu,
\end{equation*}
where $f_0\equiv1$ and the two parities of $h$ give the following choices:
\[
 \renewcommand{\arraystretch}{1.32}
 \begin{array}{@{}c@{\qquad}c@{\qquad}c@{\qquad}c@{}}
 \toprule
 h & \beta_\nu & f_{2k}(x) & f_{2k+1}(x)\\
 \midrule
 2t & \alpha_\nu q_\nu^t(1+q_\nu/d^2) & x^k & 2d x^{k+1}/(d^2+x)\\
 2t+1 & (2/d)\alpha_\nu q_\nu^{t+1} & x^k & x^k(d^2+x)/(2d)\\
 \bottomrule
 \end{array}
\]
In either row every $f_j$ is nondecreasing on $[0,\infty)$.
If $a$ or $b$ is even, then $f_a f_b=f_{a+b}$. If both are odd, the assumption forces $h$ to be even. In the first row we then have
\[
 f_a(x) f_b(x)= f_{a+b}(x)\,\frac{4d^2x}{(d^2+x)^2}
 \le f_{a+b}(x),
\]
since $(d^2+x)^2-4d^2x=(d^2-x)^2$.
Applying the weighted Chebyshev sum inequality to the spectral representation above gives
\begin{equation}\label{eq:cheb}
 w_{h+a}w_{h+b}
 \le w_h \sum_{\nu=1}^r\beta_\nu f_a(q_\nu)f_b(q_\nu)
 \le w_h w_{h+a+b}.
\end{equation}
Indeed, subtracting the first expression from the middle one gives
\[
 \sum_{\mu<\nu}\beta_\mu\beta_\nu
 \bigl(f_a(q_\nu)-f_a(q_\mu)\bigr)
 \bigl(f_b(q_\nu)-f_b(q_\mu)\bigr)\ge0.
\]
This proves the second statement. 

Every subdivision graph belongs to $\Bclass$,
so the second implies the third statement.

Finally, $P_3=S_{K_2}$ has $w_{2k}=3\cdot2^k$ and $w_{2k+1}=4\cdot2^k$. If $h,a,b$ are all odd, these formulas give $w_{h+a}w_{h+b}=\tfrac98w_hw_{h+a+b}>w_hw_{h+a+b}$ on $P_3$.
Thus, the third implies the first statement.
\end{proof}

%\newpage
We conclude by extending the equality characterization of Ili\'c and Stevanovi\'c~\cite{IS} from $(a,b)=(1,2)$ to every pair of positive lengths. 
We examine the equality conditions in each of the two steps in~\eqref{eq:cheb}.

\begin{corollary}\label{cor:equality}
Let $G$ have at least one edge, and let $a,b\ge1$.
\begin{enumerate}
 \item If $a$ or $b$ is even, equality holds in~\eqref{eq:base} if and only if $G$ is regular.
 \item If both are odd, equality holds in~\eqref{eq:base} if and only if $G$ is $2$-regular.
\end{enumerate}
\end{corollary}

\begin{proof}
Take $h=0$ and $d=2$. Then $\beta_\nu>0$ exactly when
$P_\nu\one_X\ne0$. Since $f_a$ and $f_b$ are strictly increasing for positive $a,b$, the sum in the proof of Theorem~\ref{thm:shift} vanishes precisely when a single weight is positive. Equivalently, $\one_X$ lies in one eigenspace of $Q$. Since $B$ is the incidence matrix of $G$,
\[
 Q\one_X=BB^\tr\one_X=2B\one_Y=2(d_v)_{v\in V(G)}.
\]
Thus equality in the first step of~\eqref{eq:cheb} is equivalent to regularity of $G$. If the common degree is $\delta$, the corresponding eigenvalue is $q=2\delta>0$.

When either length is even the second step is always an equality. For two odd lengths it is an equality exactly when
$16q=(4+q)^2$, or equivalently $q=4$. This gives $\delta=2$.
\end{proof}

\paragraph{Declaration of AI Use.}
The first author used ChatGPT (OpenAI) to help formulate the parity criterion in Theorem~\ref{thm:shift}, develop its spectral proof, and derive the equality cases in Corollary~\ref{cor:equality}. ChatGPT also assisted
with computational checks, literature searches, and the drafting and revision of the manuscript. The authors take full responsibility for the content of this paper.

\end{document}